\documentclass[letterpaper,10pt]{article} 
\usepackage{opticameet3} %% use version 3 for proper copyright statement

\newcommand\authormark[1]{\textsuperscript{#1}}

\usepackage{amsmath,amssymb}
\usepackage[colorlinks=true,bookmarks=false,citecolor=blue,urlcolor=blue]{hyperref} %pdflatex

\begin{document}

%\title{A Wavelet-Domain Multichannel Noise Suppression and Coherent Signal Enhancement framework for Distributed Acoustic Sensing}
%\title{A Wavelet-Domain Multichannel Noise Suppression Framework for Distributed Acoustic Sensing}
\title{A Wavelet-Domain Multichannel Denoising Framework for Distributed Acoustic Sensing}
%\title{A Wavelet-Domain Multichannel Denoising Framework for Waveform Coherence Enhancement in Distributed Acoustic Sensing}

% \author{Author name(s)}
% \address{Author affiliation and full address}
% \email{e-mail address}

\author{Jiawei Luo\authormark{1,*}, Ekhiñe Irurozki\authormark{1,2} and Élie Awwad\authormark{1}}

\address{\authormark{1}T\'{e}l\'{e}com Paris, Institut Polytechnique de Paris, 19 place Marguerite Perey, 91120 Palaiseau, France\\
\authormark{2}University of the Basque Country, Bilbao, Spain}

\email{\authormark{*}jiawei.luo@telecom-paris.fr} %% email address is required

%% Do not add a copyright statement. Optica will add it.

\begin{abstract}
%%We propose a wavelet-domain multichannel DAS denoising framework that models local noise statistics, uses random-matrix theory to identify signal-carrying components, and assigns Wiener weight by estimated signal power. Experiments demonstrate noise suppression while enhancing coherence.
We propose a wavelet-domain multichannel DAS denoising framework and apply it to data recorded from two offshore submarine fiber cables. Experiments demonstrate noise suppression while enhancing waveform coherence for a wide range of SNR. \copyright 2026 The Author(s)
\end{abstract}

\section{Introduction}
%1.Why DAS is important;
%2.Why propagation events appear across multiple adjacent channels;
%3.What exploitable cross-channel correlations arise from this propagation; How existing multi-channel denoising methods utilize these correlations.
Distributed acoustic sensing (DAS) turns an optical fiber into a densely sampled sensing array, enabling continuous observation of acoustic and seismic wave propagation over long distances. A propagating wave is recorded by several neighboring channels with different amplitudes and arrival delays, resulting in correlated variations across channels. Existing multichannel denoising methods exploit cross-channel coherence to suppress noise using a deep learning approach~\cite{jdas2023}. However, machine learning (ML)-based methods often require retraining for a new dataset, while coherence-based methods can be affected by noise that is also correlated across DAS channels.

%Research Gap AND Literature review
%Question 1: Which eigenvalue of the principal component is beyond the noise
%After we select some of the components
%Question 2: How much signal power is reliably captured by these retained principal components?

%PCA-based denoising exploits multichannel redundancy by representing the data with a set of principal components, in which dominant signal structures are often concentrated in a limited number of components \cite{MP-PCA2016}. However, correlated noise can also produce structured principal components in the DAS data. Therefore, the key problem is not simply to identify correlated components, but to determine whether their observed power exceeds that expected from the local noise. The Marčenko–Pastur distribution from random matrix theory defines the eigenvalue range expected from noise alone, providing a criterion for identifying signal-carrying components \cite{MP1967, MP-PCA2016}. However, DAS noise can have unequal power across channels and can also be cross-channel correlated, which limits direct application of the standard noise model.

%Contribution
In this work, we propose a training-free framework for multichannel DAS denoising using discrete wavelet transform (WT). First, we apply the WT to each channel of the DAS data. To reduce the shift sensitivity of the discrete WT, the denoising is repeated for multiple time-shifted versions of the data, and the inverse-shifted reconstructions are averaged following the principle of translation-invariant wavelet transform \cite{wavelet2000}. The core of the denoising process works as follows: within each wavelet band, the local noise covariance matrix is computed~\cite{fastmcd1999,waveletPCAdenoing2006} and used to approximately whiten the noise in the data. Afterwards, similarly to Principal Component Analysis, we project the data to a lower-dimensional space and remove components below the noise threshold based on random matrix theory \cite{MP1967, MP-PCA2016}. For the retained components, we estimate the signal power captured by the retained components using spike covariance model~\cite{eigenstructure2007} as an approximate reference, which is then used to compute Wiener gains for retained components.

\section{Principle of the Proposed Framework}

%\ea{Elie's reduced version of the principle of the proposed algorithm:\\
Our denoising principle consists of three steps: preprocessing, multichannel denoising, and reconstruction. During \textbf{preprocessing}, the temporal mean of each DAS channel is removed. First, a four-level symlet-4 discrete wavelet transform is applied independently to each channel along the time axis, which produces one approximation band, $A_4$, and four detail bands, $D_4$, $D_3$, $D_2$ and $D_1$. The use of wavelet-domain denoising is motivated by~\cite{wavelet2000}. For each wavelet band, the multichannel wavelet coefficient matrix is partitioned into spatial blocks $\mathbf{Y}^k\in\mathbb R^{p\times L}$ with $k$ being the spatial block index, $p$ the number of spatial DAS channels per block, and $L$ the number of wavelet coefficients.  This spatial block is again cut into consecutive temporal windows of size $n$. We denote $\mathbf{Y}^k_j\in\mathbb R^{p\times n}$ the temporal window $j$ of the $k$-th block. 

Second, for \textbf{denoising}, we compute the noise covariance matrix \(\widehat{\mathbf R}^{k}\) from each spatial block \(\mathbf Y^k\)  by applying the minimum covariance determinant (MCD)~\cite{fastmcd1999} to each wavelet band (while in~\cite{waveletPCAdenoing2006}, MCD is applied only to the detail band $D_1$). Then, we approximately whiten the noise in $\mathbf Y^k_j$ by computing $\mathbf Z^k_j=(\widehat{\mathbf R}^{k})^{-1/2}\mathbf Y^k_j$ to reduce cross-channel noise correlations. Then, we characterize the local cross-channel structure in the matrices $\mathbf{\mathbf Z}^k_j$ by computing the second-moment matrix $\mathbf S^k_j=\frac1n\mathbf{Z}^k_j(\mathbf{Z}^k_j)^{\mathsf T}$. Given that $\mathbf{S}_j$ can vary substantially when estimated over short observation windows due to measurement noise and finite sample, we compute a weighted average of it and apply an eigenvalue decomposition as follows: $\overline{\mathbf S}^k_j
=
\frac14\mathbf S^k_{j-1}
+\frac12\mathbf S^k_j
+\frac14\mathbf S^k_{j+1}
=
\mathbf U^k_j
\operatorname{diag}(\ell^k_{j1},\ldots,\ell^k_{jp})
(\mathbf U^k_j)^{\mathsf T}$ where the columns of \(\mathbf U^k_j\) are the spatial eigenvectors and \(\ell^k_{ji}\) with $i\in[1:p]$ are the corresponding eigenvalues. Afterwards, we use the Marčenko–Pastur (MP) theorem as an asymptotic case for component selection \cite{MP1967, MP-PCA2016}. For a noise-only matrix \(\mathbf Z\)  with independent, zero-mean, unit-variance entries, the empirical eigenvalue distribution of \(\mathbf S=\frac1n \mathbf Z \mathbf Z^T\) asymptotically follows the MP law as $p, n \to \infty$, the eigenvalues of $\mathbf S$ lie in the interval $[\lambda_-, \lambda_+]$, where $\lambda_\pm = (1 \pm \sqrt{\gamma})^2$ with $\gamma=p/n$. Eigenvalues within this interval can therefore be attributed to noise, whereas eigenvalues exceeding $\lambda_+$ indicate the presence of a signal. Our denoising technique exploits this result: we set to zero all eigenvalues smaller than $\lambda_+$ and reconstruct the data using only the components whose eigenvalues exceed this threshold.
%The Marčenko–Pastur theorem provides a noise threshold for eigenvalues, the selected components retain only the eigenvalues that are greater than $\ell_+=(1+\sqrt{q})^2$, where $q=p/n$, and treat the remaining components as noise. 
%For each retained component, the observed eigenvalue contains both signal and unit-noise power and is affected by high-dimensional sampling. Hence, we estimate the underlying signal power in each retained eigenvalue as
For each retained component, we estimate the signal power projected onto the retained principal component using the spiked covariance model~\cite{eigenstructure2007} as an approximation:
$P_{ji}=\frac{\theta_{ji}^{2}-\gamma}
{\theta_{ji}+\gamma}$ where $\theta_{ji}
=
\frac{
\ell_{ji}-1-\gamma+
\sqrt{(\ell_{ji}-1-\gamma)^2-4\gamma}
}{2}$ and where we dropped the spatial index $k$ to avoid cumbersome notations. The corresponding Wiener gain applied to each retained principal component is $g_{ji}=\dfrac{P_{ji}}{P_{ji}+1}$ if $\ell_{ji}>\lambda_+$ and $0$ otherwise. Finally, the denoised block $\widehat{\mathbf{Y}}^k_j$ is computed as follows:
$$\widehat{\mathbf Y}^k_j=
(\widehat{\mathbf R}^k)^{1/2}
\mathbf U^k_j
\operatorname{diag}(g^k_{j1},\ldots,g^k_{jp})
(\mathbf U_j^k)^{\mathsf T}(
\widehat{\mathbf R}^k)^{-1/2}
\mathbf Y^k_j $$ 

Third, the denoised approximation and detail bands are \textbf{reconstructed} using the inverse wavelet transform. The complete decomposition, denoising, and reconstruction procedure is repeated for eight circular shifts of $(0,2,4,...,14)$ temporal samples. Each reconstructed result is shifted back to its original position and the eight results are averaged.

\begin{figure}[t]
  \centering
  % left side： synthetic test
  \begin{minipage}[t]{0.67\textwidth}
    \vspace{0pt}
    \centering
    \includegraphics[width=\linewidth]{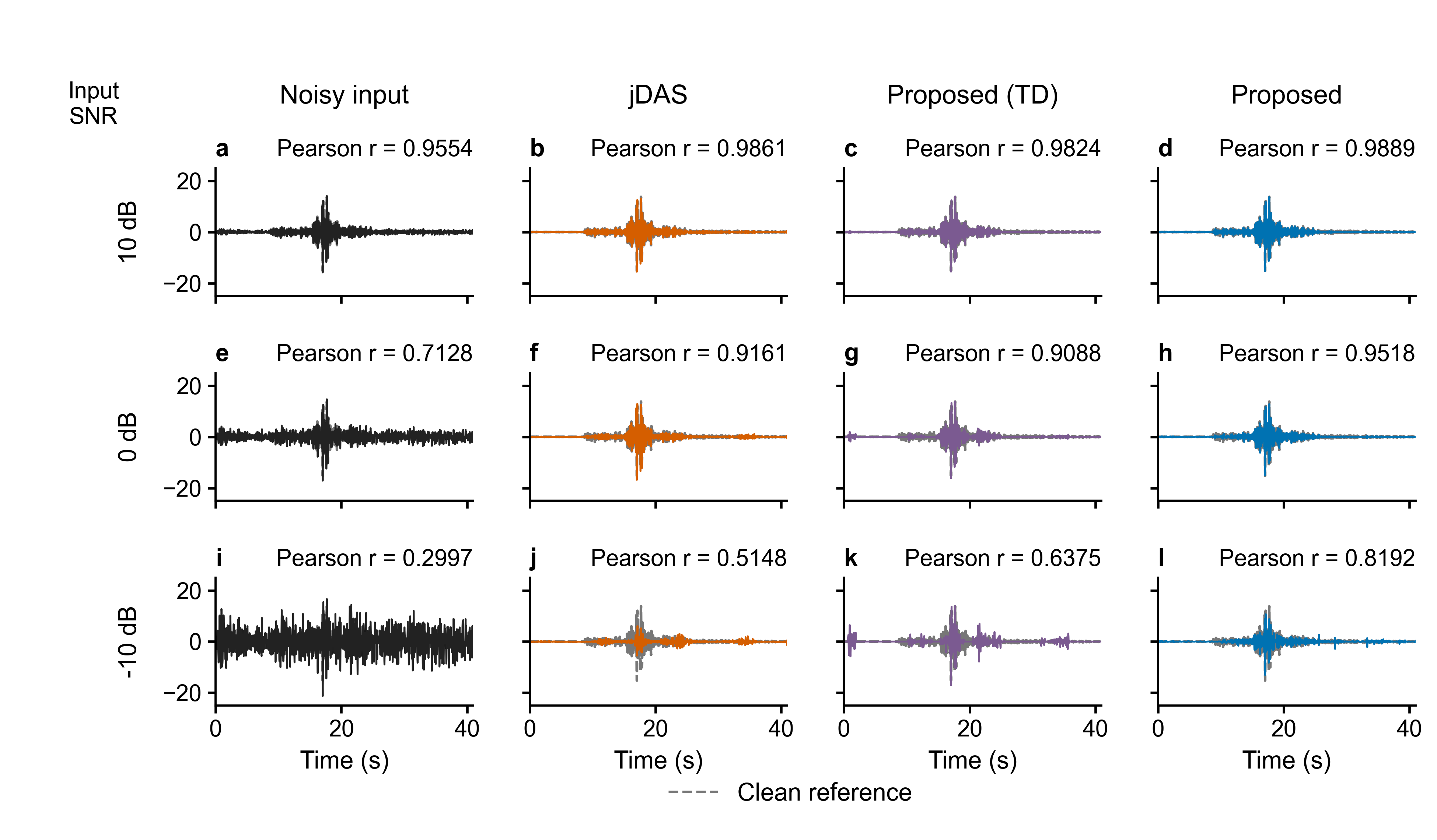}
  \end{minipage}\hfill
  % right side： table and clean reference
  \begin{minipage}[t]{0.30\textwidth}
    \vspace{0pt}
    \centering

    \begingroup
      \makeatletter
      \def\@captype{table}
      \makeatother
      \caption{Output SNR (dB).}
      \label{tab:synthetic_snr}
    \endgroup

    {\footnotesize
  \setlength{\tabcolsep}{2.5pt}
  \renewcommand{\arraystretch}{1.15}

  \begin{tabular}{cccc}
    \hline
    \shortstack{Input\\SNR}
    & jDAS
    & \shortstack{Proposed\\(TD)}
    & Proposed \\
    \hline
    10
    & 14.83 & 13.80 & \textbf{15.54} \\
    0
    & 8.54 & 7.10 & \textbf{9.14} \\
    $-10$
    & 0.28 & 0.35 & \textbf{2.88} \\
    \hline
  \end{tabular}
  \par
}

    \vspace{8pt}
    \includegraphics[width=0.85\linewidth]
      {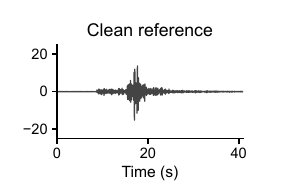}
  \end{minipage}
  \caption{Performance of proposed denoising algorithm on synthetic data: (a-l) DAS channel $150$.}
  \label{fig:synthetic}
\end{figure}

\section{Experimental Setup and Results}
%Should I mention that JDAS adds white Gaussian noise to generate synthetic data and we add real-world noise to generate synthetic data?
We evaluated the proposed method on synthetic DAS data and real DAS recordings using the pretrained jDAS models as a baseline~\cite{jdas2023}. The real dataset comprised HCMR cable records and Nestor cable records from submarine fiber cables offshore Methoni, Greece\cite{jdas2023}. Each HCMR record contained 650 DAS channels, whereas each Nestor record contained 880 channels, both with a gauge length of 19.2 m. All records contained $2048$ temporal samples at a sampling rate of $50$Hz. The synthetic data contained $300$ channels and $2048$ samples per channel. The synthetic data are generated by adding measured ambient noise as background to a clean waveform.  A clean seismic waveform provided by jDAS\cite {jdas2023} is copied across $300$ channels, with a one-sample delay between adjacent channels. Background data are constructed from the first $512$ samples selected from each of four DAS recordings from the HCMR and Nestor datasets. These segments are divided into $128$-sample blocks and interleaved to form a $2048$-sample background. The background amplitude is scaled to obtain input SNRs of $-10$, $0$, and $10$ dB. Our proposed denoising framework uses a temporal window from a local block containing $p=12$ channels and $n=32$ wavelet coefficients. The MCD support fraction is set to $0.75$~\cite{waveletPCAdenoing2006}.

%he proposed framework used a four-level Sym4 wavelet transform. We used eight circular time shifts (0, 2, 4, …, 14 samples), each shifted input was denoised in the wavelet domain and reconstructed by the inverse wavelet transform. The outputs were shifted back to their original time positions and averaged\cite{wavelet2000}. Each temporal window from a local block contained 12 channels and 32 wavelet coefficients. For noise statistic estimation, we selected the $35$ \% of columns with the lowest energy from each spatial block in each wavelet band. 

\begin{figure*}[t]
    \centering
        \includegraphics[width=0.99\textwidth,trim=8mm 14mm 10mm 5mm,clip]{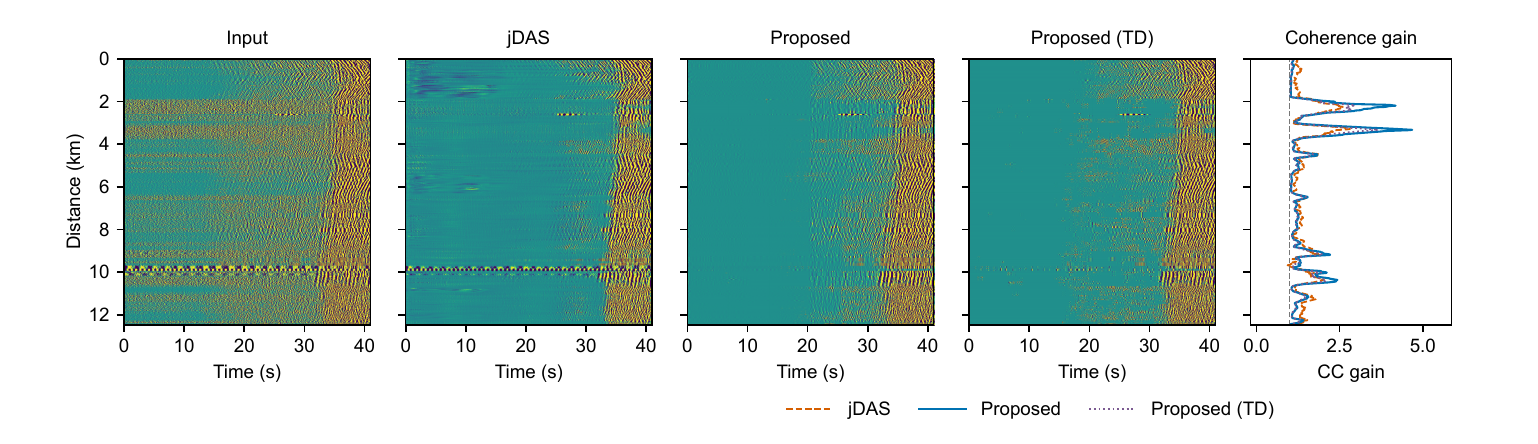}%
\\ 
        \includegraphics[width=0.99\textwidth,trim=8mm 14mm 10mm 8.5mm,clip]{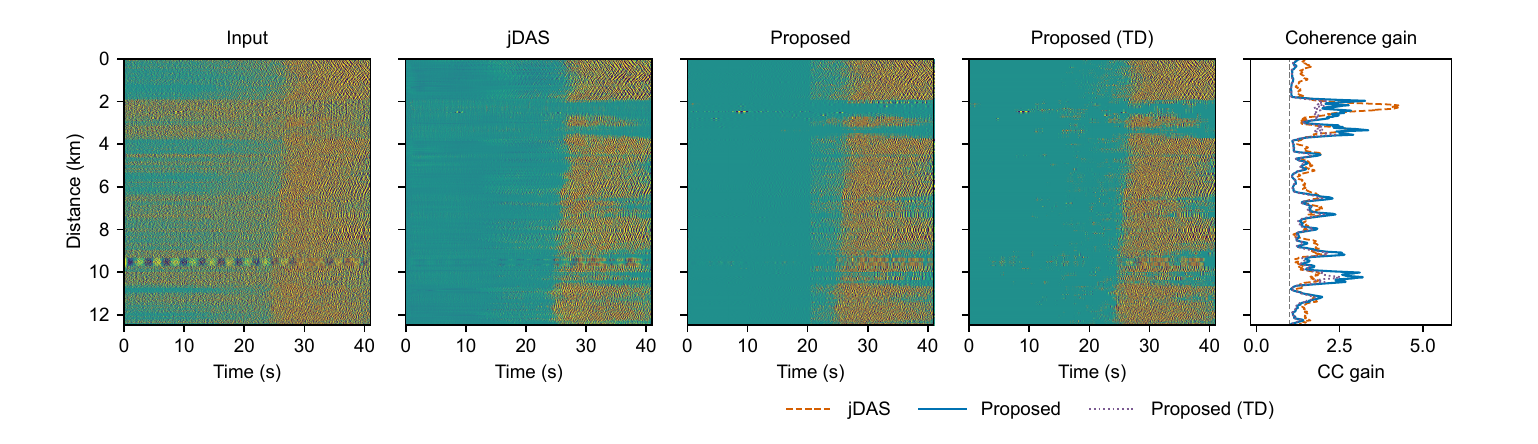}%
\\ 
%        \includegraphics[width=0.99\textwidth,trim=8mm 14mm 10mm 8.5mm,clip]{Figs/Nestor_event04}%
%\\ 
        \includegraphics[width=0.99\textwidth,trim=8mm 4mm 10mm 8.5mm,clip]{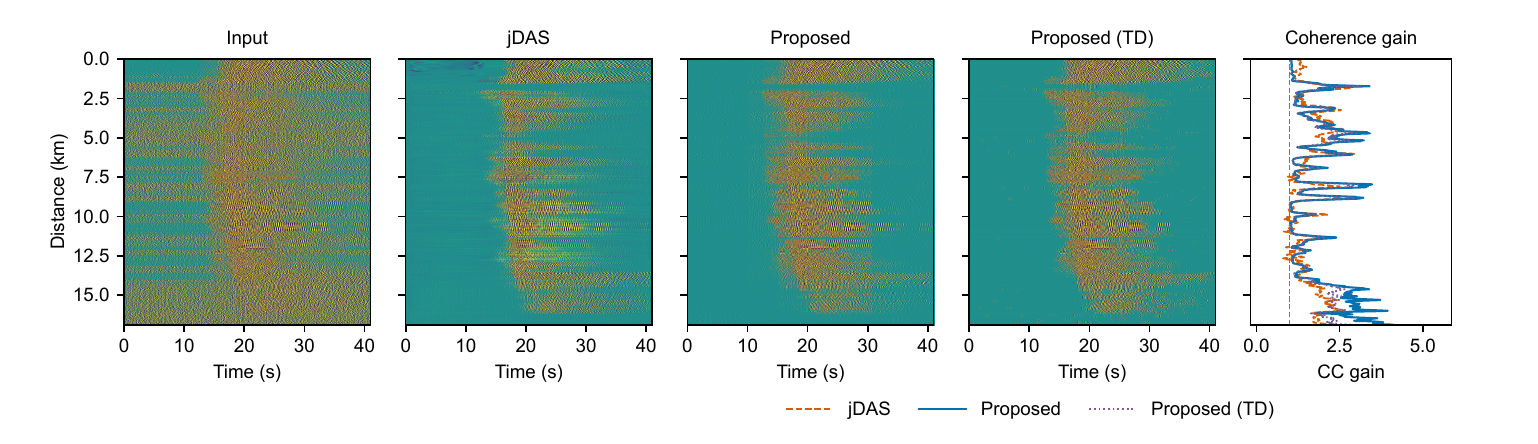}%
    \caption{Performance on real-world data. The first and second rows are from the HCMR cable, the third row is from the Nestor cable. The vertical dotted line marks a gain of 1.}
    \label{fig:real}
\end{figure*}

We compare jDAS with the proposed framework as well as its time-domain variant (Proposed TD), which omits both wavelet decomposition and cycle spinning to assess the relevance of denoising in the wavelet transform domain. For synthetic data, shown in Figure~\ref{fig:synthetic}, waveform similarity is measured using the zero-lag Pearson correlation between the denoised output and the clean reference at channel $150$ over $2048$ samples. The output SNR in Table~\ref{tab:synthetic_snr} are computed over the complete $300\times2048$ matrix as $\mathrm{SNR}_{\mathrm{out}}=10\log_{10}\bigl(\|\mathbf X_{\mathrm{ref}}\|_F^2/\|\widehat{\mathbf X}-\mathbf X_{\mathrm{ref}}\|_F^2\bigr)$, where $\mathbf X_{\mathrm{ref}}$ and $\widehat{\mathbf X}$ denote the clean reference and denoised output, respectively. At input SNRs of $-10$, $0$, and $10$ dB, the proposed framework improved the output SNR over jDAS by $2.60$, $0.60$, and $0.71$ dB. At $-10$ dB, the jDAS algorithm suppresses the signal amplitude, whereas our proposed method effectively preserves the original amplitude. For real-world data, we compared waterfall plots using the same scale. Following Eq.~(4) in~\cite{jdas2023}, we evaluate local waveform coherence using an $11$-channel neighborhood around each DAS channel ($5$ neighboring channels on each side). Local coherence is computed as the average peak cross-correlation across channel pairs within the neighborhood. The channel coherence (CC) gain is defined as the ratio of local coherence after and before denoising. Figure~\ref{fig:real} presents two different HCMR-cable recordings in the first two rows and one Nestor-cable recording in the third row. The proposed framework reduces ambient noise and enhances lo\textit{}cal waveform coherence, similarly to jDAS, but without requiring offline training.

\section{Conclusion}
%We proposed a wavelet-domain multichannel denoising framework for DAS data and evaluated its performance on HCMR and Nestor submarine fiber cable records. Results show that the proposed framework effectively suppresses noise in both synthetic and real DAS data without using a deep learning approach. Future work will focus on optimizing temporal windows and averaging weights, and applying the framework to various DAS datasets.

We proposed a wavelet-domain multichannel denoising framework for DAS data and evaluated its performance on HCMR and Nestor submarine fiber cable records. Results show that the proposed framework effectively suppresses noise and enhances local waveform coherence without using a deep learning approach. Such coherence enhancement benefits coherence-based seismological analyses. Future work will focus on optimizing temporal windows and averaging weights, and applying the framework to various DAS datasets.

%ref, conclusion change, title, image， orange

%\section{Acknowledgments}
\textit{This work received funding from ANR within the SAFER project (grant ANR-24-CE42-3114).}

\bibliographystyle{opticajnl}
\bibliography{sample}

\end{document}